\documentclass{article}

\usepackage[preprint]{unireps_2026}

\usepackage[utf8]{inputenc} 
\usepackage[T1]{fontenc}    
\usepackage{hyperref}       
\usepackage{url}            
\usepackage{booktabs}       
\usepackage{amsfonts}       
\usepackage{nicefrac}       
\usepackage{microtype}      
\usepackage{xcolor}         

\usepackage{graphicx}
\usepackage{subcaption}
\usepackage{hyperref}

\title{Probing the Representational Structure of Food and Social Craving in the Human Brain}

\author{%
  Anna Palatkina \qquad Jie Mei \\
  Interdisciplinary Transformation University Austria \\
  \texttt{anna.palatkina@it-u.at}\qquad\texttt{jie.mei@it-u.at}
}

\begin{document}

\maketitle

\begin{abstract}
  Fasting and social isolation can each induce state-specific cravings. Previous studies have investigated if food cues after fasting and social cues after isolation elicit similar neural activations in midbrain. How these states shape the relationships among neural representations of different visual cues across various brain regions remains unclear. We reanalyzed fMRI data from a cohort of 32 participants who viewed food, flowers and social cues following baseline, fasting and social isolation sessions. For each brain region, we estimated cross-validated, noise-normalized Mahalanobis distance dissimilarities among nine cue-by-session conditions and described their representational geometry using representational dissimilarity matrices (RDMs) and hierarchical clustering. Our results suggested that different regions organize cue-session variants differently: some show patterns related to session, others to cue identity, and others demonstrated more complex patterns, for example, distinguishing deprivation-matched cues (social after isolation and food after fasting). We therefore compared participant-level neural RDMs across regions with nine model RDMs capturing cue identity, session identity, and deprivation-matched cue conditions to quantify these observed patterns. Across all combinations of cortical, subcortical and midbrain regions, some significant associations with model RDMs were observed (228 out of 531 combinations survived global false-discovery-rate (FDR) correction,  $p_{\mathrm{FDR}}<0.001$). Together, these results illustrate regional variation in the representational geometry of cues across baseline and deprivation states, while leaving open whether the observed patterns reflect deprivation-specific mechanisms. Code is available at: \href{https://github.com/Anna-Palatkina-itu/probing_rsa_fasting_social_isolation}{https://github.com/Anna-Palatkina-itu/probing\_rsa\_fasting\_social\_isolation}.

\end{abstract}

\section{Introduction}

Food and social interaction are key human needs, and can both give rise to a strong sense of craving when deprived. When either is unavailable, the resulting motivational state may alter how relevant cues are processed. Tomova and colleagues \cite{tomova2020acute} explored whether social isolation produces a craving-like state analogous to hunger. They studied 40 participants who underwent two deprivation sessions, i.e., fasting and social isolation, and reported that social isolation elicited midbrain responses resembling those observed during food craving. Focusing on the substantia nigra/ventral tegmental area (SN/VTA), the authors used mixed-effects model to test the effects of cue type, session, and their interaction on neural responses, multivariate pattern classification and representational similarity analysis (RSA) \cite{kriegeskorte2008representational}. A classifier trained to distinguish food cues from flower control cues after fasting also distinguished social cues from flower cues after isolation at above-chance levels. For RSA, they quantified dissimilarity between average multivoxel response patterns as one minus the Pearson correlation, showing that the neural pattern elicited by social cues after isolation was more similar to the pattern elicited by food cues after fasting than by food cues at baseline.

Here, we revisit data from Tomova et al.~\cite{tomova2020acute} to examine how food, social, and control cues are represented across a broader set of cortical, subcortical, and midbrain regions. We explore whether neural patterns distinguish cue categories and experimental conditions, or show more specific pattern in relation to deprivation states (response to social cues after isolation vs. food cues after fasting). Our approach goes beyond asking whether deprivation states produce different overall activity levels: by comparing neural representational dissimilarity matrices against multiple experimental model RDMs (hypothesis-driven binary RDMs; see Figure \ref{fig:rdms} in Appendix A), it identifies which specific factors (cue identity, experimental session, or combination in which the cue matches the deprived need) organize the pattern of (dis)similarity between conditions. By comparing these possibilities across regions, we sought to determine whether the same factors organized neural representations throughout the regions studied or whether that organization varied by region.

\begin{figure}[htbp]
    \centering
    \includegraphics[width=0.6\linewidth]{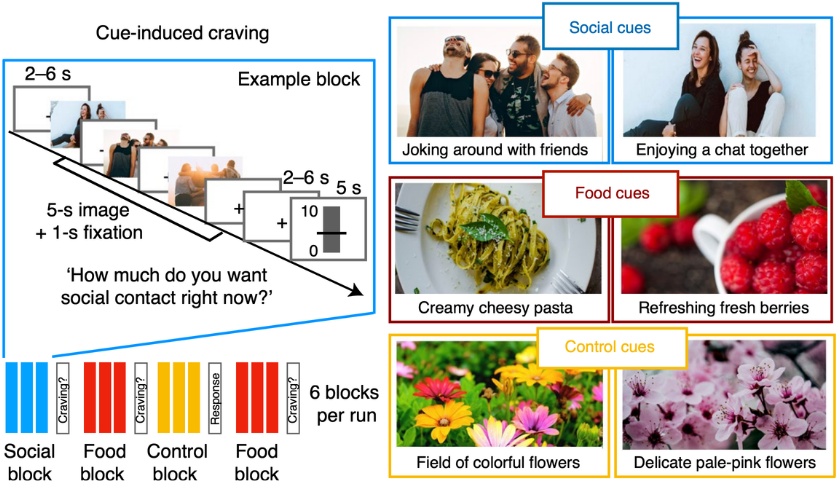}
    \caption{Cue-induced craving task and example stimulus blocks, adapted from Tomova et al.~\cite{tomova2020acute} with permission. Participants viewed social, food, and control cues and rated their current desire for social contact or food. The corresponding ratings are shown in Figure~\ref{fig:demographics_10_hours_craving} in Appendix A.}
    \label{fig:isolation_setup}
\end{figure}

\section{Methods}

\paragraph{Experimental design and data acquisition.} We reanalyzed data from 32 participants in Tomova et al. \cite{tomova2020acute}, acquired through 3 days of experiments: (i) day 1: social isolation, where participants spent 10 hours isolated from social interactions, (ii) day 2: 10 hours of fasting and (iii) day 3: a baseline day with no restrictions. Per each fMRI session, participants completed 6 runs (a run in this setup is a continuous functional data acquisition, during which participants viewed shown images; there is a brief pause between runs); each run containing six cue blocks: two blocks each for social activities pictures, a pictures of food, and flowers as control cues(Fig.~\ref{fig:isolation_setup}). Every 2 hours during deprivation, participants were asked to rate their level of craving (Fig. \ref{fig:demographics_10_hours_craving}, bottom panel). Before the experiment, each participant completed a UCLA loneliness questionnaire \citep{russell1996ucla} as well as answered questions about their social network (number of close relationships and monthly interactions), body mass index (BMI) and age (see Fig. \ref{fig:demographics_10_hours_craving}, top panel).

\paragraph{FMRI data processing and analysis.} fMRI data were preprocessed with fMRIPrep \cite{esteban2019fmriprep}, including registration and skull stripping. First-level analyses were implemented in Nipype \cite{gorgolewski2011nipype}. Regions of interest were defined using the probabilistic midbrain atlas of Pauli et al. \cite{pauli2018high} and the cortical and subcortical Harvard--Oxford atlases from FSL \cite{jenkinson2012fsl}, threshold 25\%. Both preprocessing and first-level analysis code was adapted from the original study by Tomova et al. \cite{tomova2020acute}. Participant-specific masks were intersected across sessions and runs and then with each ROI. ROI was retained for a given participant only if at least 80\% of that ROI was covered by the intersected mask, with at least 10 voxels left after intersections, leading to inclusion of a lower number of participants ($n=20$--$32$) per ROI. We therefore computed 1952 neural RDMs (32 participants by 61 brain regions) and later excluded 105 RDMs from the analysis as they did not satisfy the inclusion criteria described above.

\paragraph{Representational similarity analysis}

\begin{figure}[htbp]
    \centering

    \includegraphics[width=0.95\textwidth]{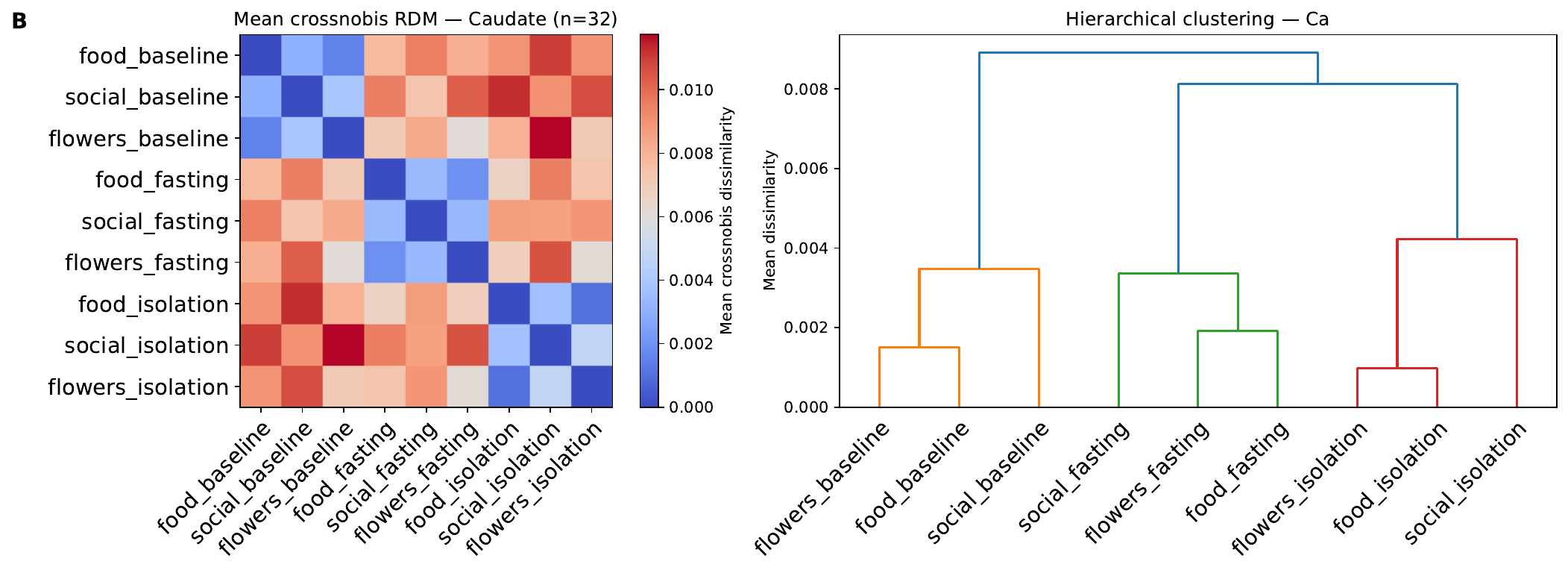}
    \includegraphics[width=0.95\textwidth]{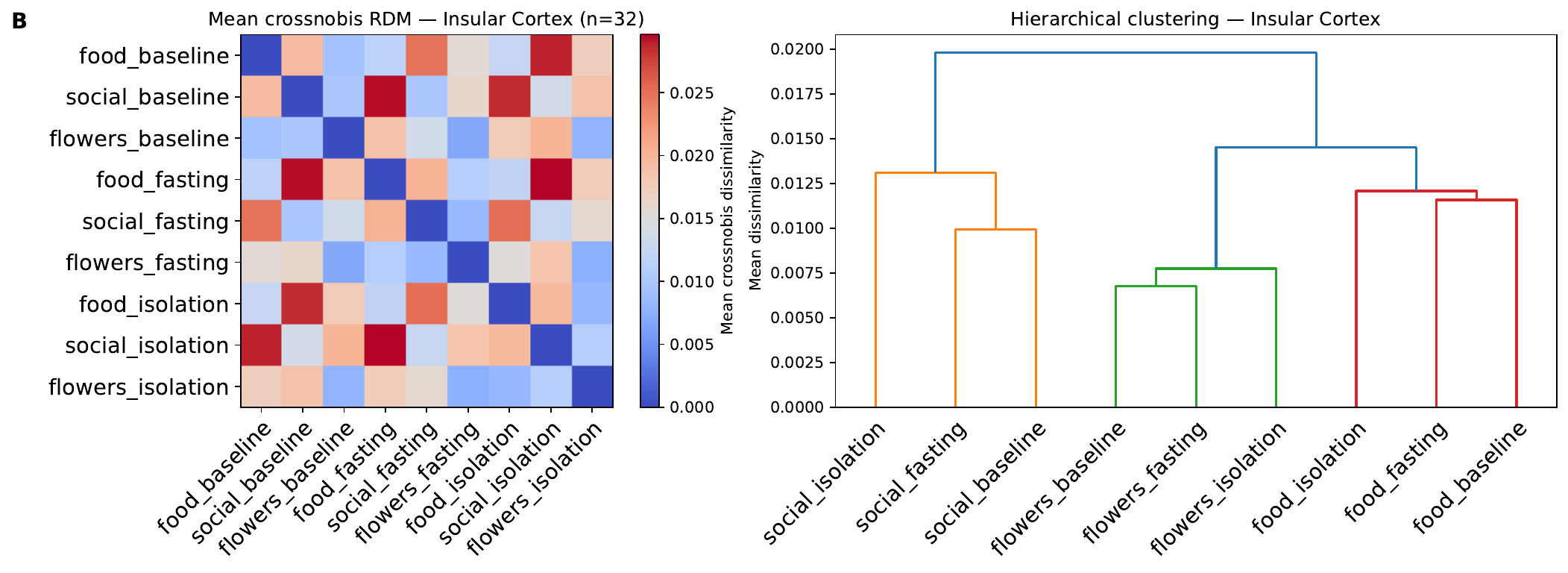}
    \includegraphics[width=0.95\textwidth]{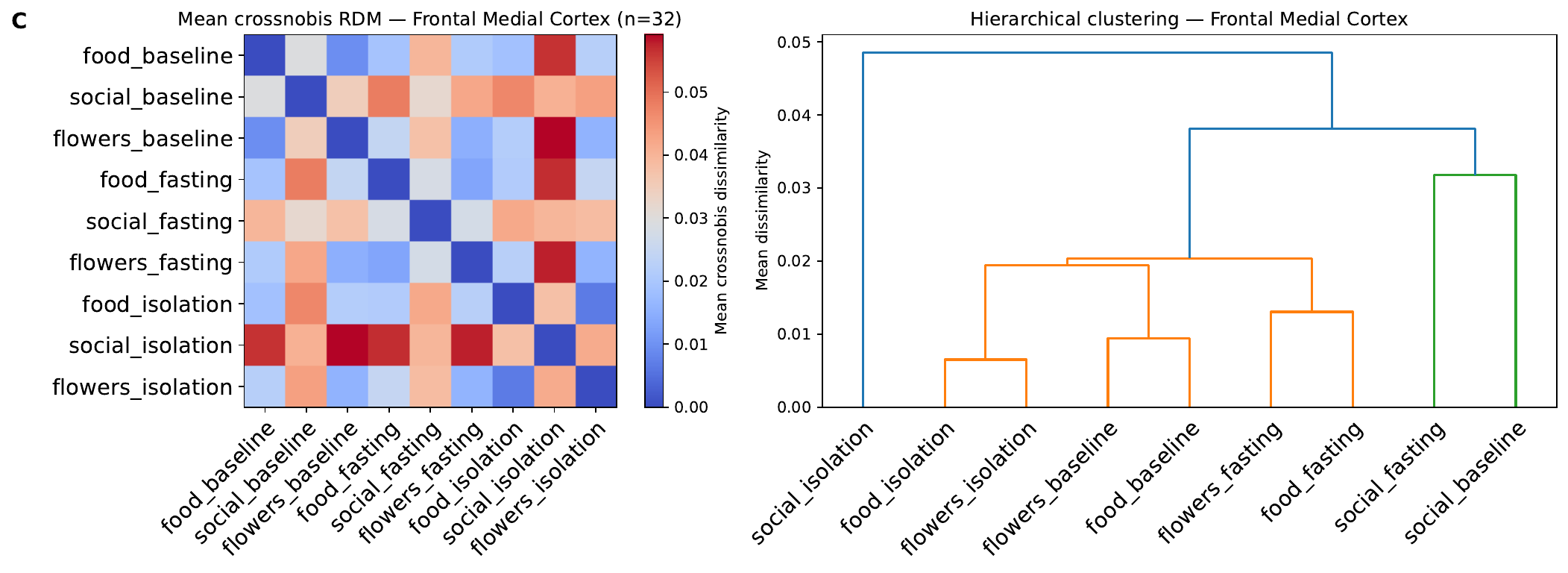}
    \caption{Mean crossnobis representational dissimilarity matrices and hierarchical clustering for three illustrative ROIs. Rows show (A) caudate, (B) insular cortex, and (C) frontal medial cortex. For each ROI, the left panel shows the group-mean RDM across nine cue-by-session conditions; warmer colors indicate greater dissimilarity. The right panel shows hierarchical clustering of the same conditions based on their mean dissimilarities. The ROIs shown were chosen to illustrate clear, visually interpretable patterns. Similar results were observed in other regions; the examples are illustrative rather than exhaustive.}
\label{fig:hierarchy}
\end{figure}

We calculated cross-validated Mahalanobis (crossnobis in rsatoolbox \cite{van2025python}) dissimilarities between the nine conditions (3 cues * 3 sessions), using runs as cross-validation partitions. This metric accounts for the covariance structure of measurement noise and, under independent cross-validation partitions, provides distance estimates without a positive noise bias. Noise covariance was estimated from first-level residuals pooled across runs and sessions, with diagonal shrinkage. This yielded a \(9 \times 9\) RDM per participant and ROI. We averaged RDMs for each region across participants and applied average-linkage hierarchical clustering to visualize regional patterns (Fig. \ref{fig:hierarchy}). These group-average dendrograms are descriptive and statistical analysis was done on participant-level RDMs, not averaged.

Motivated by the representational patterns we observed across brain regions, we constructed nine binary model RDMs (Fig. \ref{fig:rdms}) to quantify whether different ROIs showed stronger correspondence to specific patterns. Three cue models separated each cue category (i.e., social, food, and control) from the other two across sessions (Fig. \ref{fig:rdms}, top row). Three session models separated each session (i.e., baseline, fasting and social isolation) from the other two across cues (Fig. \ref{fig:rdms}, middle row). The remaining models separated social cues after isolation, food cues after fasting, or the two deprivation-matched conditions together, from the remaining conditions (Fig. \ref{fig:rdms}, bottom row). Following Schütt et al. \cite{schutt2023statistical} study where authors measured the pairwise dissimilarities between conditions for each subject and each model, we correlated participant-level neural RDM separately for each ROI with each binary model RDM using Spearman’s $\rho$. Because neural RDMs are hollow and symmetric, we used only the upper-triangular entries for each correlation (36 unique entries). We tested the participant-level correlations against zero with two-sided one-sample t-tests and applied Benjamini–Hochberg FDR correction across ROI–model tests. Confidence intervals for mean correlations were obtained by bootstrapping participants with 10,000 resamples.

\section{Results}

\begin{figure}[htbp]
    \centering
    \includegraphics[width=0.7\linewidth]{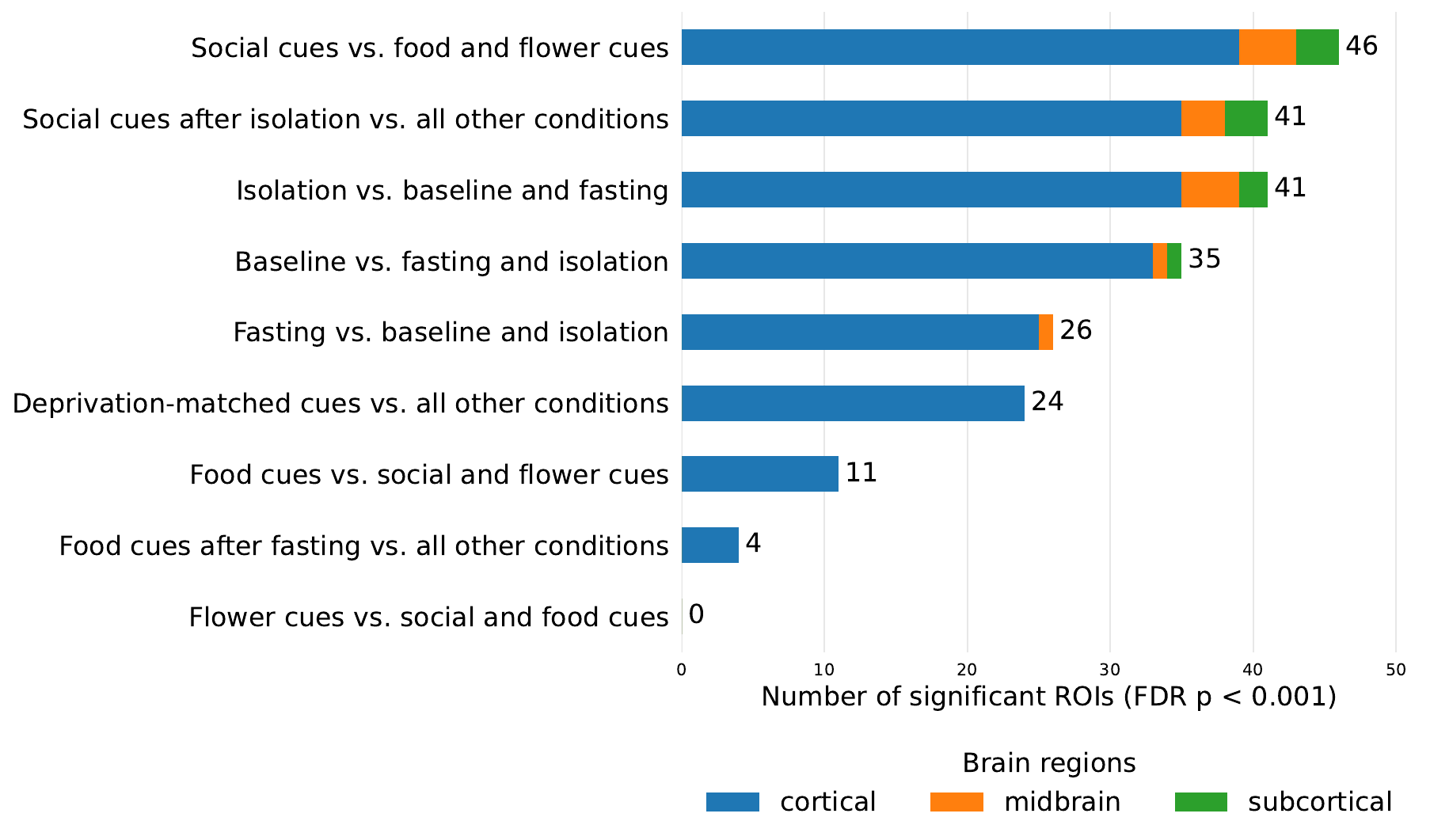}
    \caption{Number of ROIs showing a significant positive association with each model RDM, shown by brain regions. Significance was defined as FDR-corrected $p < 0.001$; numbers at the ends of bars indicate the total number of significant ROIs across brain regions.}
    \label{fig:signif_roi_distrib}
\end{figure}

\paragraph{Representational structures across ROIs.} The group-average RDMs and dendrograms illustrate distinct patterns captured by different ROIs (Fig. \ref{fig:hierarchy}). In the caudate, representations cluster primarily by session, with baseline, fasting, and isolation conditions forming separate groups. In the insular cortex, representations instead cluster by cue category across sessions. In the frontal medial cortex, the pattern is more complex: social cues are differentiated from the other cues, while social cues after isolation appear particularly distinct. These visual descriptive results were supported by the statistical tests, for example, in the frontal medial cortex, both the social-cue model ($\rho=0.512$) and the social-after-isolation model ($\rho=0.381$) were positively associated with neural RDMs (with $p_{\mathrm{FDR}}<0.001$ in both).

\paragraph{Distribution of ROI-model associations.} 

Across all brain regions analyzed, 228 positive ROI-model associations out of 531 (59 brain regions that survived inclusion criteria by 9 model RDMs) survived global FDR correction (Fig.~\ref{fig:signif_roi_distrib}). Accordingly, an ROI could be associated with more than one model. The social-cues-versus-other-cues model showed positive associations in the largest number of regions (46 ROIs; $p_{\mathrm{FDR}}<0.001$), closely followed by the isolation-session model (41 ROIs) and the social-after-isolation model (41 ROIs). Associations were also found for the baseline-versus-deprived-sessions model (35 ROIs) and the combined deprivation-matched model (24 ROIs). Fewer regions were associated with food cues (11 ROIs), and none were associated with flower cues.

\paragraph{The most significant ROI–model associations.}

For each model, we identified the ROIs with the lowest FDR-adjusted $p$-value. The social-cue model was most significantly associated with the temporooccipital middle temporal gyrus (mean $\rho=0.718$, 95\% CI $[0.667, 0.767]$, $p_{\mathrm{FDR}}=4.66\times10^{-21}$), and the food-cue model with the insular cortex (mean $\rho=0.406$, 95\% CI $[0.341, 0.473]$, $p_{\mathrm{FDR}}=4.65\times10^{-12}$). The baseline-versus-deprived-sessions model was most significantly associated with the occipital pole (mean $\rho=0.507$, 95\% CI $[0.418, 0.591]$, $p_{\mathrm{FDR}}=2.66\times10^{-11}$), the fasting model with the occipital fusiform gyrus (mean $\rho=0.439$, 95\% CI $[0.354, 0.526]$, $p_{\mathrm{FDR}}=5.03\times10^{-10}$), and the isolation model with the intracalcarine cortex (mean $\rho=0.479$, 95\% CI $[0.374, 0.579]$, $p_{\mathrm{FDR}}=2.57\times10^{-9}$). 
Associations were also observed for models targeting deprivation-matched conditions. The social-after-isolation model was positively associated with the anterior division of the superior temporal gyrus (mean $\rho=0.414$, 95\% CI $[0.338, 0.485]$, $p_{\mathrm{FDR}}=6.29\times10^{-11}$), the postcentral gyrus with food cues after fasting (mean $\rho=0.166$, 95\% CI $[0.106, 0.226]$, $p_{\mathrm{FDR}}=1.90\times10^{-5}$), and the posterior middle temporal gyrus with the combined matched-cues model (mean $\rho=0.126$, 95\% CI $[0.086, 0.164]$, $p_{\mathrm{FDR}}=2.41\times10^{-6}$). No positive association with the flower-cue model survived the $p_{\mathrm{FDR}}<0.001$ threshold.

\paragraph{Midbrain regions.} 

Within the midbrain, the social-cue model showed positive associations with the nucleus accumbens (mean $\rho=0.353$, CI $[0.269, 0.437]$), the hypothalamus (mean $\rho=0.286$, CI $[0.207, 0.365]$), the globus pallidus internus (mean $\rho=0.176$, CI $[0.115, 0.240]$) and putamen (mean $\rho=0.177$, CI $[0.113, 0.243]$). All session-related model RDMs showed a significant association with the caudate, with the highest mean $\rho=0.310$ (CI $[0.192, 0.427]$; the isolation-versus-other-sessions model).  The parabrachial pigmented nucleus was only associated with the isolation model (mean $\rho=0.197$, CI $[0.109, 0.285]$). The social-after-isolation model was positively associated with the hypothalamus, nucleus accumbens, and globus pallidus internus (all $p_{\mathrm{FDR}}<0.001$, CI 95\%).

\section{Conclusions, limitations and future directions}

We examined how the representational structures of food, social, and flower cues varies across baseline, fasting, and social-isolation sessions. Using fMRI data from 32 participants, we computed residual-normalized cross-validated Mahalanobis (crossnobis) dissimilarities among the nine cue-by-session conditions for each ROI. We first visualized group-average RDMs and hierarchical clustering results, then compared participant-level neural RDMs with nine models of cue identity, session identity, and deprivation-matched cue conditions. 

Our results indicate that representational patterns varies across regions: some were more consistent with cue identity, others with session or specific cue–session conditions. Across the ROIs analyzed, the social-cue model was associated with the largest number of regions, while session models, as well as models that highlight social cues after isolation or food cues after fasting, were also encoded by a subset of ROIs. Overall, the findings suggest that cue identity is a prominent organizing feature of these neural representations, with additional region-specific variations across experimental sessions and deprivation-matched conditions. The spatial distribution of significant ROI--model associations across the brain is shown in Fig. \ref{fig:rdms_roi_brain} in Appendix, with ROIs corresponding to each of the nine model RDMs. 

The majority of the model-RDM associations are related to social cues. One possible explanation for the large number of ROIs associated with social cues is that these cues depict faces and people, engaging specialized visual processing mechanisms  \cite{kanwisher1997fusiform},  although our analysis cannot rule out alternative explanations. It would be interesting to conduct additional analyses to distinguish facial and body recognition processes versus social-related ones. It is also important to note that because the models were tested separately, their associations do not establish unique or independent effects, nor do the matched-cue models directly test a cue-by-session interaction or demonstrate a shared craving mechanism. Investigating these interactions and their effects will be an important direction for future work.

\bibliographystyle{plain}
\bibliography{references}

\newpage
\clearpage
\appendix
\section{Appendix}

\begin{figure}[htbp]
    \centering
    \includegraphics[width=0.85\textwidth]{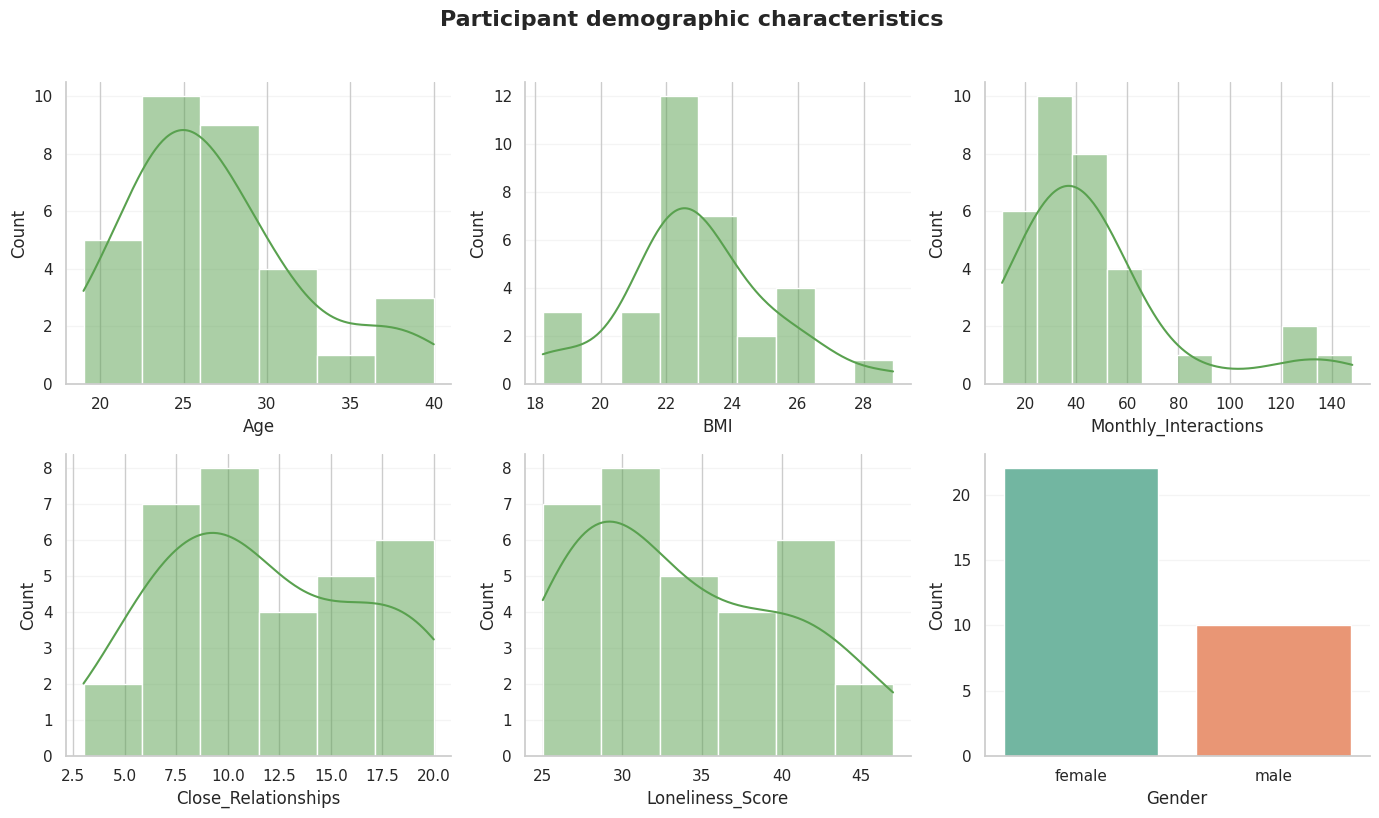}\\[0.5cm]
    \includegraphics[width=0.85\textwidth]{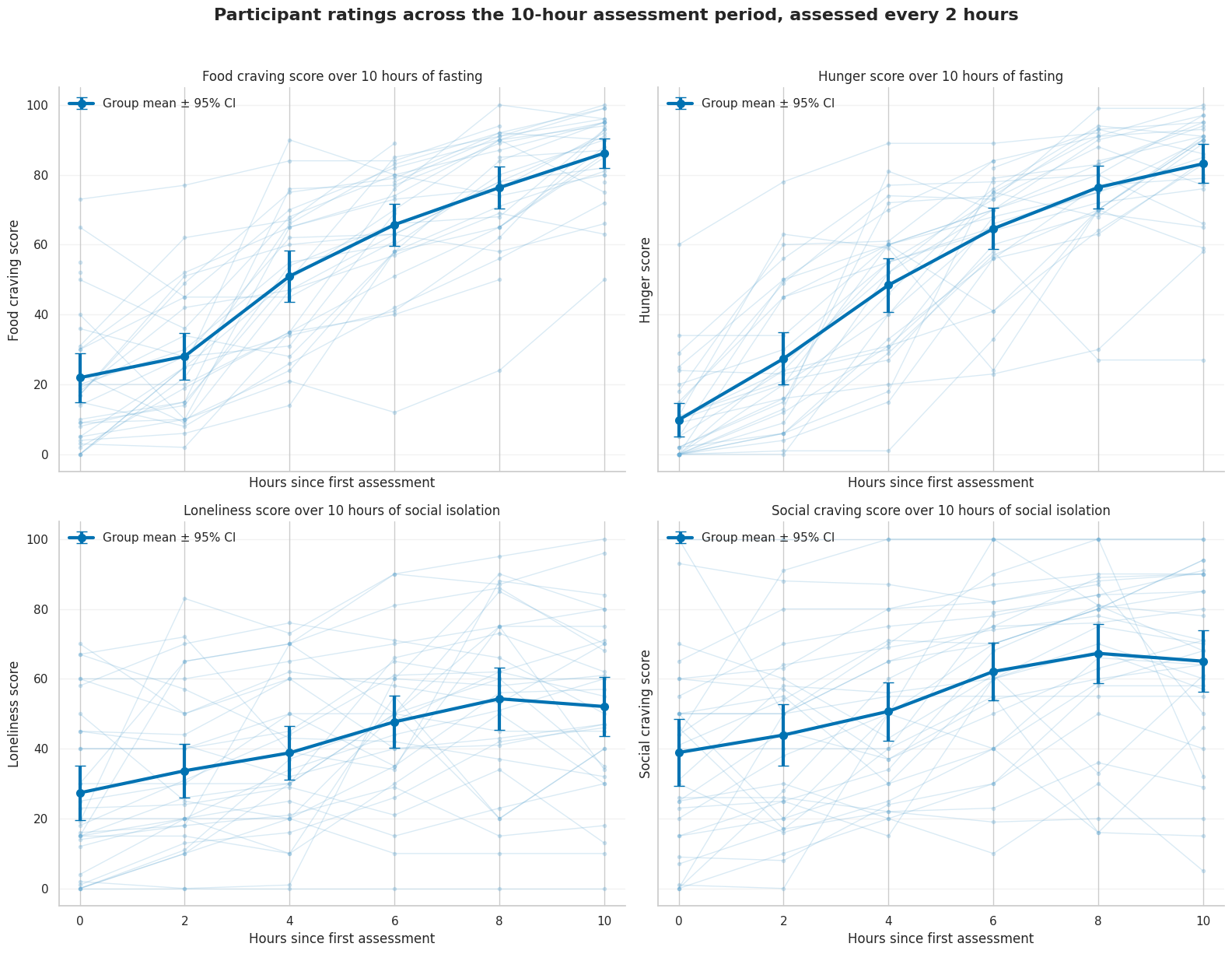}
    \caption{\textbf{Participant characteristics and ratings during the 10-hour assessment period. } \textit{Top panel:} Participant demographic and social characteristics (age, BMI, monthly interactions, close relationships, loneliness score, and gender). \textit{Bottom panel:} Individual ratings of food craving, hunger, loneliness, and social craving, assessed every 2 hours. Faint lines are trajectories of individual participants and solid lines represent group means with 95\% confidence intervals. Metadata is taken from Tomova et al.~\cite{tomova2020acute}, published on OpenNeuro.\protect\footnotemark}
\label{fig:demographics_10_hours_craving}
\end{figure}
\footnotetext{\url{https://openneuro.org/datasets/ds003242/versions/1.0.0}}

\begin{figure}[ht]
  \centering
  \includegraphics[width=\textwidth]{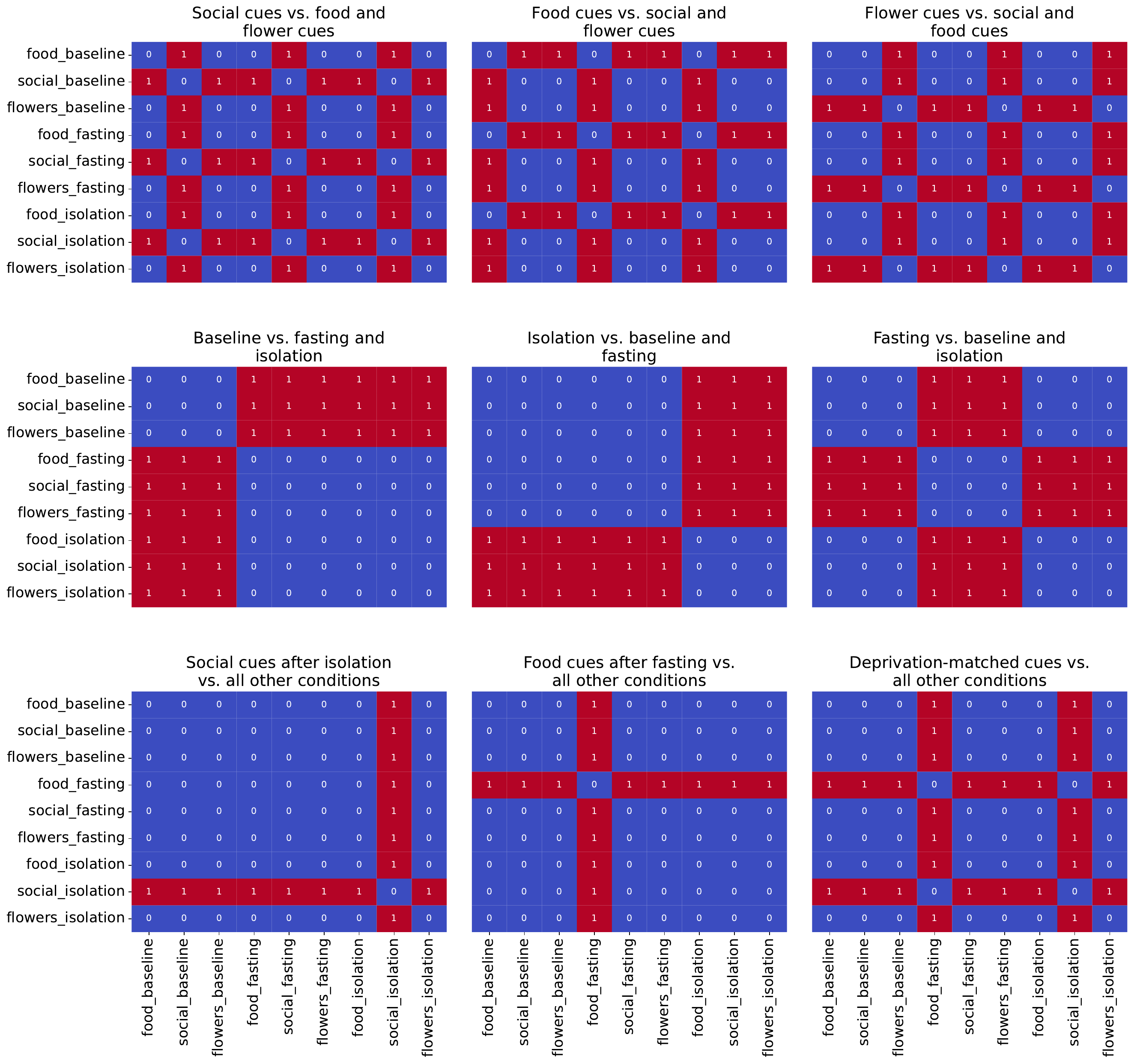}
  \caption{\textbf{Hypothesis-driven binary model RDMs.} Each matrix represents a hypothesized pattern of dissimilarity across the nine cue-by-session conditions (food, social, and flower cues presented at baseline, after fasting, or after isolation). Entries of 1 indicate between-group dissimilarity; entries of 0 indicate within-group pairs. The nine models capture differences by cue identity (top row), session condition (middle row), and specific cue–deprivation relationships (bottom row). Further, specific cue–deprivation relationships can be divided into social cues after isolation (bottom row, left), food cues after fasting (bottom row, middle), and deprivation-matched cues (bottom row, right).}
  \label{fig:rdms}
\end{figure}

\begin{figure}[ht]
  \centering
  \includegraphics[width=\textwidth]{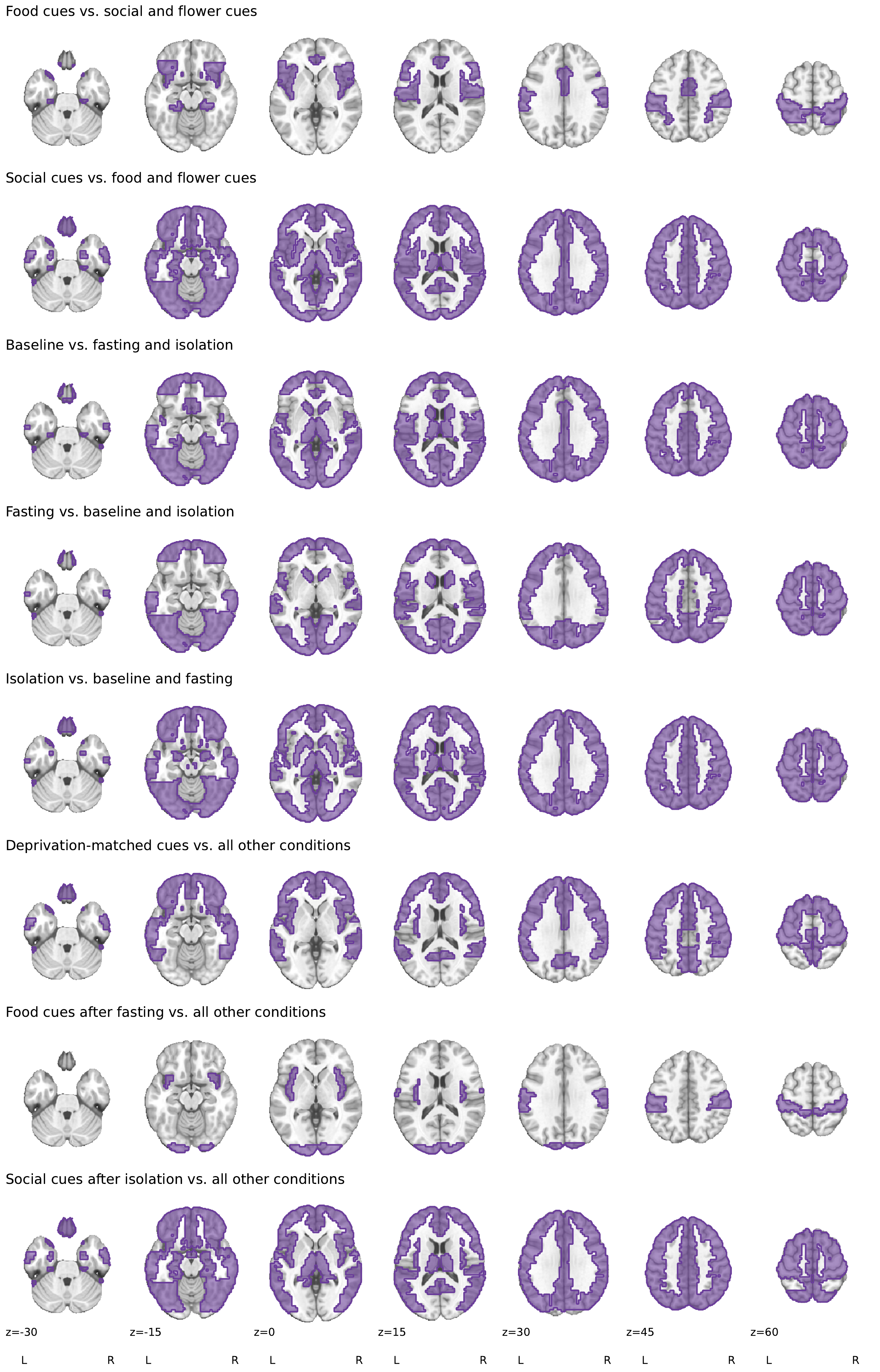}
  \caption{\textbf{ROI-level results corresponding to 8 out of 9 model RDMs defined in Figure} \ref{fig:rdms} (no ROI-model associations were significant for the flower cues model RDM). Each row corresponds to one model RDM. Colored regions indicate parcels with a significant positive association with the corresponding model RDM ($p_{\mathrm{FDR}}<0.001$).}
  \label{fig:rdms_roi_brain}
\end{figure}

\end{document}